\documentclass[aps, prb, twocolumn, superscriptaddress,preprintnumbers]{revtex4-2}
\usepackage{bm}
\usepackage{physics}
\usepackage{physics2}
\usepackage{amsmath,amsfonts,mathtools}
\usepackage[most]{tcolorbox}
\usepackage{slashed}
\usepackage{times}
\usepackage{multirow}
\usepackage{graphicx}
\usepackage{float, color, xcolor}
\usepackage{mathrsfs}
\usepackage{mathdots}
\usepackage{bbm}
\usepackage{tabularx}
\usepackage{comment} 
\usepackage[colorinlistoftodos]{todonotes}
\definecolor{rred}{rgb}{0.9, 0.0, 0.0}
\definecolor{bblue}{rgb}{0.0, 0.0, 0.9}
\definecolor{mmagenta}{rgb}{0.9, 0, 0.9}
\usepackage[
pagebackref=false,
colorlinks=true,
linkcolor=bblue,
urlcolor=mmagenta,
filecolor=mmagenta,
citecolor=rred,
pdfstartview=FitV,
pdftitle={},
pdfauthor={},
pdfsubject={},
pdfkeywords={},
pdfpagemode=UseNone,
bookmarksopen=true
]{hyperref}
\usepackage{orcidlink}

\begin{document}

\title{{Proposal of a Topological Space-Time Crystal in the Honeycomb Lattice Fermion System Driven by Surface Acoustic Waves}}

\author{Naoki Itsui\,\orcidlink{0009-0006-0563-0716}}
\email{naoki.itsui@issp.u-tokyo.ac.jp}
\affiliation{The Institute for Solid State Physics, the University of Tokyo, Kashiwa, Chiba 277-8581, Japan}

\author{Masafumi Udagawa\,\orcidlink{0000-0003-3102-813X}}
\email{masafumi.udagawa@gakushuin.ac.jp}
\affiliation{Department of Physics, Gakushuin University, Mejiro, Toshima-ku, Tokyo 171-8588, Japan}

\author{Takashi Oka\,\orcidlink{0000-0003-1746-5368}}
\email{oka@issp.u-tokyo.ac.jp}
\affiliation{The Institute for Solid State Physics, the University of Tokyo, Kashiwa, Chiba 277-8581, Japan}

\date{\today}

\begin{abstract}
Periodic driving is a powerful tool for controlling quantum matter and realizing phases without equilibrium counterparts. 
Most studies consider spatially uniform drives; a propagating wave instead breaks spatial and temporal translations separately while preserving a combined space-time translation, thereby realizing a space-time crystal. 
Here we study noninteracting fermions on the honeycomb lattice whose nearest-neighbor hoppings are modulated by the strain field of a surface acoustic wave (SAW), a setting motivated by graphene and Kitaev quantum spin liquids. 
Using the generalized Floquet--Bloch theory of space-time crystals, we compute the bulk and edge quasienergy spectra as functions of the SAW polarization, wave vector, amplitude, and frequency. 
Circularly polarized SAWs gap out the Dirac points, whereas linearly polarized SAWs leave them gapless. 
When the SAW frequency is comparable to the bandwidth, the system enters an anomalous Floquet phase, in which chiral edge modes traverse both the zero- and $\pi$-quasienergy gaps while all bulk Floquet bands have zero Chern number.
A van Vleck expansion traces the gap to an effective Haldane-type next-nearest-neighbor hopping and relates its magnitude to the strain amplitude, wave vector, and frequency. 
Finally, we discuss applications to graphene and Kitaev quantum spin liquids and show that a SAW-induced Majorana gap in $\alpha$-RuCl$_3$ can be opened.

\end{abstract}

\maketitle


\section{Introduction}

\begin{figure*}[t!]
    \centering
    \includegraphics[width=0.9\textwidth]{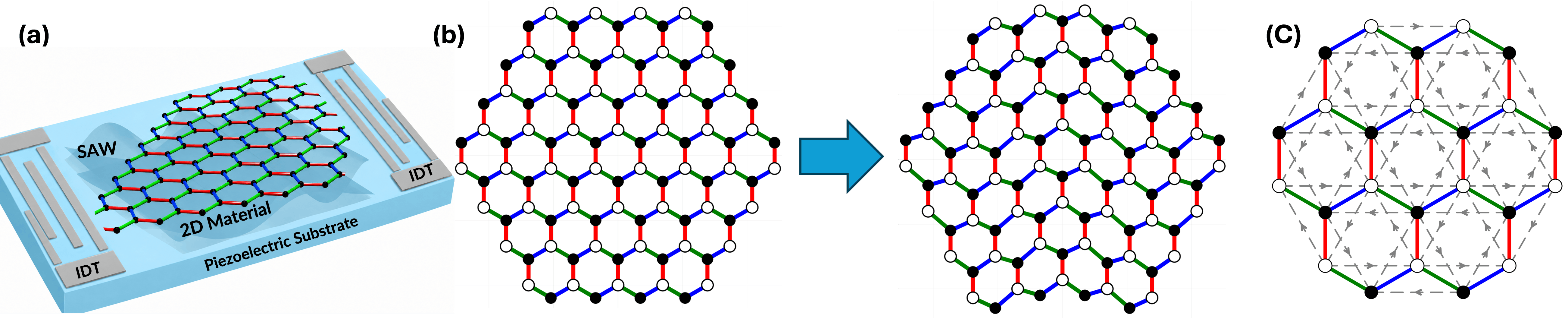}
    \caption{(a) Schematic illustration of SAW-driven fermions on the honeycomb lattice. SAWs generated on a piezoelectric substrate propagate through the honeycomb lattice. (b) The strain field periodically modulates the nearest-neighbor bond lengths, which in turn modulates the hopping integrals $ J_a $ in both space and time. The displacement field shown here is $ u_x = u_{0x} \cos\qty(\bm{Q}\cdot\bm{r}+\phi_x) $ and $ u_y = u_{0y} \cos\qty(\bm{Q}\cdot\bm{r}+\phi_y)$ with $u_{0x} = 0$, $u_{0y} = 0.2$, $Q_x = \pi/2$, $Q_y = 0$, and $\phi_x = \phi_y = 0$. (c) Haldane-type next-nearest-neighbor hopping.}
    \label{fig:Honeycomb_strain_SAW}
\end{figure*}

Periodically driven quantum systems have been studied extensively, both because the drive provides a flexible experimental knob and because it gives rise to phases of matter without equilibrium counterparts. In Floquet engineering, a time-periodic drive is used to design effective static Hamiltonians~\cite{Bukov-DAlessio-Polkovnikov-2015, Eckardt-2017, Oka-Kitamura-2019}. A prominent application is the creation of Floquet topological phases~\cite{Oka-Aoki-2009, Kitagawa-2010, Lindner-2011, Rudner-2013,Roy-Harper-2017,Yao-Yan-Wang-2017,Harper-review-2020,Rudner-review-2020}, including anomalous Floquet phases. These anomalous phases have no static analog: chiral edge states appear even though all bulk bands have zero Chern number~\cite{Kitagawa-2010, Rudner-2013, Maczewsky-2017, Wintersperger-2020}. A representative example in solids is graphene driven by circularly polarized light, where the drive opens a gap at the Dirac points and induces an anomalous Hall effect without a static magnetic field~\cite{Oka-Aoki-2009, McIver-2020}. In all these examples the drive is spatially uniform, so the temporal periodicity alone reshapes the band structure of the crystal.

The analysis of periodically driven crystals rests on Floquet theory~\cite{Shirley-1965, Sambe-1973}. It maps the time-dependent problem onto a static eigenvalue problem in an extended (Sambe) space, so that nonperturbative effects of the drive can be treated exactly. For a spatially uniform drive, translations by a lattice vector and by the driving period are independent symmetries. The driven states are then labeled by a crystal momentum and a quasienergy, which reflect the discrete translation symmetries in space and time, respectively.

Space-time crystals generalize this setting~\cite{Xu-Wu-2018}. Their Hamiltonians are invariant under translation by the driving period and under combined translations in space and time, but not under spatial translations alone. A spatial translation can then be compensated by a time translation. Absorbing or emitting a quantum of the drive (a phonon for an acoustic wave) therefore changes the crystal momentum by $\bm Q$ in addition to changing the quasienergy by $\Omega$. As a result, each Floquet sector is shifted in momentum according to its index, and the energy--momentum Brillouin zone is tilted~\cite{Xu-Wu-2018, Gao-Niu-2021, Peng-2022}. This momentum-shifted coupling leads to phenomena absent under uniform driving, such as quasienergy bands that wind around the quasienergy zone~\cite{Xu-Wu-2018}, intraband Zener tunneling~\cite{Gao-Niu-2021}, and topological phases in lattices with a single orbital per site~\cite{Peng-2022}. Further theoretical work has addressed semiclassical dynamics~\cite{Gao-Niu-2022}, symmetry and topological classifications~\cite{Wang-Wan-2022, Chenhang-Wu-2026}, space-time Floquet operators~\cite{Melkani-Paulose-2025}, and shockwave-like singularities that arise when the wave velocity approaches the quasiparticle velocity~\cite{Oka-2025, Jablan-2025}. Topological space-time crystals have been realized in electrical circuits and acoustic metamaterials~\cite{Zhang-Cao-Qian-Yuan-Zhang-2025, Tong-Zhang-Li-Zhang-Qiu-2026}. In quantum materials, the natural realization is a crystal driven by a propagating wave~\cite{OlivaLeyva-Naumis-2016, Yang-Esin-2024, Oka-2025}.

Surface acoustic waves (SAWs) provide a concrete realization of such a drive. 
A SAW is an elastic wave confined to the surface of a solid; when it propagates beneath a two-dimensional material, it subjects the material to a periodic strain that travels at the sound velocity~\cite{Mandal-Banerjee-2022, Nie-2023}. 
SAWs are excited electrically on piezoelectric substrates to which two-dimensional materials can be coupled, and the device design sets their frequency and propagation direction. 
Honeycomb systems with Dirac-like low-energy excitations, namely Dirac electrons in graphene~\cite{Castro-2009-review}  and Majorana fermions in Kitaev quantum spin liquids~\cite{Kitaev-2006}, are natural platforms for studying  how propagating strain reshapes quantum states. Strain modulates the bond-dependent hoppings and, in the long-wavelength, low-energy limit, acts as a pseudo-gauge field of opposite sign in the two valleys~\cite{Vozmediano-2010, Bhalla-Vignale-Rostami-2022, Sano-Ominato-Matsuo-2024, Zemouri-Champagne-Maiti-2025, Matsumoto-2025, Tanaka-Yanase-2026}. 
This coupling gives rise to responses specific to SAWs~\cite{Sukhachov-Rostami-2020, Bhalla-Vignale-Rostami-2022, Zhao-2022}. 
SAWs can also reshape the band structure itself. Using a continuum model of massive Dirac fermions, Meril \textit{et al.} showed that two obliquely propagating SAWs create an acoustoelectric superlattice potential with flat minibands of nontrivial valley topology~\cite{Meril-Bistritzer-2025}, an acoustically tunable counterpart of moir\'e superlattices.

In this work, motivated by the theoretical formulation of space-time crystals and the recent interest in honeycomb materials driven by SAWs, we theoretically investigate fermions on a honeycomb lattice driven by SAWs using the generalized Floquet--Bloch theory for space-time crystals.
We model the effect of SAWs as a spatiotemporal modulation of the nearest-neighbor hopping integrals~\cite{Pereira-CastroNeto-Peres-2009, Rachel-Fritz-Vojta-2016} and apply the generalized Floquet--Bloch theory for space-time crystals~\cite{Xu-Wu-2018, Gao-Niu-2021, Peng-2022, Gao-Niu-2022} to obtain the quasienergy spectrum; this procedure is applicable to any noninteracting lattice model whose undriven Hamiltonian has spatial translation symmetry.
We find that a circularly polarized SAW~\cite{Liao-etal-2024} opens a gap at the Dirac points and gives rise to chiral edge states, while a linearly polarized SAW leaves the spectrum gapless.
Moreover, from the Chern numbers of the bulk quasienergy bands and the Sambe-space bulk-edge correspondence~\cite{Peng-2022}, we show that the circularly polarized SAW realizes an anomalous Floquet phase, even when the associated edge modes in the gap around $\Omega/2$ are hidden owing to the weak coupling between different Floquet sectors.
To obtain analytical insight into these results, we use a van Vleck expansion that is valid in the high-frequency limit. 
We demonstrate that the gap opening originates from a Haldane mass term whose magnitude can be controlled by the SAW amplitude, wave vector, and frequency.
Furthermore, we discuss applications of our results to graphene and Kitaev quantum spin liquids and estimate the SAW-induced Majorana gap for $\alpha$-RuCl$_3$ in a realistic parameter regime.

The rest of the paper is organized as follows. In Sec.~\ref{sec:Model}, we introduce a tight-binding model of fermions on the honeycomb lattice, and then we incorporate the effect of SAWs as a spatiotemporal modulation of the nearest-neighbor hopping integrals.
In Sec.~\ref{section:Quasienergy_band_structure}, we diagonalize the resulting Hamiltonian and obtain the quasienergy band structures in both torus and cylinder geometries.
Section~\ref{subsec:Floquet_Bloch_theory_for_oblique_space_time_crystals} briefly reviews the generalized Floquet--Bloch theory for space-time crystals.
Section~\ref{subsec:Quasienergy_band_structure_PBC} presents the bulk quasienergy band structures in a torus geometry for both linearly and circularly polarized SAWs,
and Sec.~\ref{subsec:Quasienergy_band_structure_OBC} presents the quasienergy band structure in a cylinder geometry, which reveals the chiral edge states induced by circularly polarized SAWs.
Combining these results, Sec.~\ref{subsec:Realization_of_the_anomalous_Floquet_phase} identifies the resulting state as an anomalous Floquet phase.
In Sec.~\ref{sec:Effective_model}, we analytically investigate the topologically nontrivial state induced by circularly polarized SAWs by applying a high-frequency expansion.
In Sec.~\ref{sec:Applications}, we discuss applications to graphene and Kitaev quantum spin liquids and estimate the magnitude of the SAW-induced Majorana gap using parameters relevant to $\alpha$-RuCl$_3$.
Finally, in Sec.~\ref{sec:Summary_and_Discussion}, we summarize our results and discuss their implications.


\section{SAW-driven fermions on the honeycomb lattice \label{sec:Model}}

Let us consider fermions on a honeycomb lattice. Depending on the material, the Hamiltonian may contain various terms, e.g., nearest-neighbor hopping, a staggered potential, Haldane-type next-nearest-neighbor hopping, a $ \mathbb{Z}_2 $ gauge field, and spin-orbit coupling. 
In this study, for simplicity, we focus on the following Hamiltonian with only nearest-neighbor hopping~\cite{Castro-2009-review},
\begin{align}
  \hat{H} = \sum_{a = x, y, z} \sum_{\ev{i,j}\in a} \qty( J_a \hat{c}^{\dagger}_i \hat{c}_j + \text{H.c.} ), \label{eq:hamiltonian_graphene}
\end{align}
where the summation $ \sum_{\ev{i,j}\in a} $ runs over the nearest-neighbor bonds of type $ a $, with site $ i $ on the A sublattice and site $ j $ on the B sublattice located at $ \bm{R}_j = \bm{R}_i + \bm{\delta}_a $. Here, $ \bm{R}_i $ denotes the position of site $ i $, and $ J_a $ is the hopping integral along the sublattice vector $ \bm{\delta}_a $, defined as
\begin{align}
  \bm{\delta}_x = \frac{a_0}{\sqrt{3}}
    \begin{pmatrix}
        \frac{\sqrt{3}}{2} \\
        \frac{1}{2} \\
    \end{pmatrix}
    , 
    \bm{\delta}_y = \frac{a_0}{\sqrt{3}}
    \begin{pmatrix}
        -\frac{\sqrt{3}}{2} \\
        \frac{1}{2} \\
    \end{pmatrix}
    , 
    \bm{\delta}_z = \frac{a_0}{\sqrt{3}}
    \begin{pmatrix}
        0 \\
        -1 \\
    \end{pmatrix},
\end{align}
with $ a_0 $ being the lattice constant. The primitive lattice vectors are given by $ \bm{a}_1 = \bm{\delta}_x - \bm{\delta}_z $ and $ \bm{a}_2 = \bm{\delta}_y - \bm{\delta}_z $.
The method described below can be applied to any noninteracting model as long as the undriven Hamiltonian possesses spatial translation symmetry.

When a SAW is applied to the system, the lattice is deformed, and the hopping integrals $ J_a $ are modulated in both space and time; that is, when two nearest-neighbor sites $ i $ and $ j $ move closer to (farther from) each other owing to the strain field, the hopping integral $ J_a $ is enhanced (suppressed).
We model the effect of SAWs on the fermions as a modulation of the hopping integrals $ J_a $ in both space and time, as illustrated in Fig.~\hyperref[fig:Honeycomb_strain_SAW]{\ref*{fig:Honeycomb_strain_SAW}(b)}~\cite{Pereira-CastroNeto-Peres-2009, OlivaLeyva-Naumis-2015, Rachel-Fritz-Vojta-2016, Zemouri-Champagne-Maiti-2025},
\begin{align}
    &J_a \longrightarrow J_a e^{-\beta \qty(\Delta_{ij}(a, t)-1)}, \notag \\
    &\Delta_{ij}(a, t) = \frac{1}{\abs{\bm{\delta}_a}} \abs{ -\bm{\delta}_a + \bm{u}(\bm{R}_i, t) - \bm{u}(\bm{R}_j, t) },
\end{align}
where $ \beta $ is a Gr\"uneisen parameter and $ \bm{u}(\bm{r}, t) $ is the spatiotemporally modulated displacement field generated by the SAW, whose spatial gradient gives the strain field.
Since $ \bm{R}_j - \bm{R}_i = \bm{\delta}_a $, the quantity $ \abs{\bm{\delta}_a} \Delta_{ij}(a, t) $ is the length of the deformed bond.

Here, we consider a displacement field of the form
\begin{align}
  \bm{u}(\bm{r}, t)
  =  \pmqty{u_{0x} \cos\qty(\bm{Q} \cdot \bm{r} - \Omega t + \phi_x) \\
        u_{0y} \cos\qty(\bm{Q} \cdot \bm{r} - \Omega t + \phi_y)},
\end{align}
where $ \bm{Q} $ and $ \Omega $ are the wave vector and frequency of the SAW, respectively, $ u_{0x(y)} $ is the amplitude of the displacement field in the $ x(y) $ direction, and $ \phi_{x(y)} $ is the corresponding initial phase.

To obtain the eigenstates and quasienergies of the Hamiltonian, we first assume that the SAW wavelength is much longer than the lattice constant $ a_0 $. In this case, $ \Delta_{ij}(a, t) $ can be approximated as
\begin{align}
  &\Delta_{ij}(a, t) 
  \approx 1 - \frac{\bm{\delta}_a}{\abs{\bm{\delta}_a}^2} \cdot \qty(\bm{u}(\bm{R}_i, t) - \bm{u}(\bm{R}_j, t)), \label{eq:Delta_approx} \\
  & \frac{2|s_a|}{\abs{\bm{\delta}_a}}\sqrt{u_{0x}^2+u_{0y}^2} \ll 1,
\end{align}
where $ s_a = \sin\qty(\frac{\bm{Q} \cdot \bm{\delta}_a}{2}) $, and the second line gives the condition for the validity of this approximation.
Therefore, the exponential factor can be rewritten as
\begin{align}
  &e^{-\beta \qty(\Delta_{ij}(a, t)-1)}
   = e^{A_a(\bm{Q}) \sin\qty(\bm{Q} \cdot \frac{\bm{R}_i + \bm{R}_j}{2} - \Omega t + \beta_a) },\notag \\
  &A_a(\bm{Q}) = \frac{2\beta}{\abs{\bm{\delta}_a}^2} s_a \sqrt{\qty(B^{(a)}_1)^2 + \qty(B^{(a)}_2)^2}, \notag \\
  &B^{(a)}_1 = \delta_{ax} u_{0x}\cos\phi_x + \delta_{ay}u_{0y}\cos\phi_y, \notag \\ 
  &B^{(a)}_2 = \delta_{ax} u_{0x}\sin\phi_x + \delta_{ay}u_{0y}\sin\phi_y, \notag \\
  &\cos\beta_a = \frac{B^{(a)}_1}{\sqrt{\qty(B^{(a)}_1)^2 + \qty(B^{(a)}_2)^2}}, \notag \\
  &\sin\beta_a = \frac{B^{(a)}_2}{\sqrt{\qty(B^{(a)}_1)^2 + \qty(B^{(a)}_2)^2}}, \label{eq:A_a_B_a_beta_a}
\end{align}
where $ \delta_{ab} $ denotes the $ b $ component of the sublattice vector $ \bm{\delta}_a $.
For a linearly polarized SAW with $ \phi_x = \phi_y = 0 $, these parameters reduce to $ B^{(a)}_1 = \bm{\delta}_a \cdot \bm{u}_0 $, $ B^{(a)}_2 = 0 $, $ \beta_a \in \{0, \pi\} $, and $ A_a(\bm{Q}) = \frac{2\beta s_a}{\abs{\bm{\delta}_a}^2} \abs{\bm{\delta}_a \cdot \bm{u}_0} $. Similarly, for a circularly polarized SAW with $ \phi_x = 0 $, $ \phi_y = \pi/2 $, and $ u_{0x} = u_{0y} = u_0 $, we obtain $ B^{(a)}_1 = \delta_{ax} u_{0x} $, $ B^{(a)}_2 = \delta_{ay}u_{0y} $, and $ A_a(\bm{Q}) = \frac{2u_0\beta s_a}{\abs{\bm{\delta}_a}} $, where $ \beta_a $ is the angle of the sublattice vector $ \bm{\delta}_a $ measured from the $ x $ axis.
Thus, the Hamiltonian becomes
\begin{align}
  \hat{{H}}(t) =& \sum_{a} \sum_{\ev{i,j}\in a} \qty[ J_a e^{ A_a(\bm{Q}) \sin \theta_a } \hat{c}^{\dagger}_i \hat{c}_j + \text{H.c.} ], \label{eq:Kitaev_honeycomb_majorana_saw_expanded}
\end{align}
with $ \theta_a = \bm{Q} \cdot \frac{\bm{R}_i + \bm{R}_j}{2} - \Omega t + \beta_a $.
When $ \bm{Q} = \bm{0} $, the SAW merely shifts the entire system periodically in time without deforming the lattice, and thus the Hamiltonian in Eq.~\eqref{eq:Kitaev_honeycomb_majorana_saw_expanded} reduces to the original one in Eq.~\eqref{eq:hamiltonian_graphene}.
Next, we expand the Hamiltonian in its Fourier modes. By setting $ z = A_a(\bm{Q}) $ and $ \phi = \theta_a $ in the Jacobi--Anger expansion for the modified Bessel functions $ I_n(z) $ [Eq.~\eqref{eq:jacobi_anger_modified}]~\cite{DLMF}, we obtain
\begin{align}
    \hat{{H}}(t) 
    &= \sum_{a} \sum_{\ev{i,j}\in a} \qty[ J_a  \sum_{n \in \mathbb{Z}} (-i)^n I_n(z) e^{in\phi} \hat{c}^{\dagger}_i \hat{c}_j + \text{H.c.} ] \notag \\
    &= \sum_{n \in \mathbb{Z}} \hat{{H}}^{(n)} e^{-in\Omega t}, \notag \\
    \hat{{H}}^{(n)}
    &= \sum_{a} \sum_{\ev{i,j}\in a} g_{a, n} e^{in\bm{Q} \cdot \frac{\bm{R}_i + \bm{R}_j}{2}} \qty( \hat{c}^{\dagger}_i \hat{c}_j + \hat{c}^{\dagger}_j \hat{c}_i ), \label{eq:Kitaev_honeycomb_majorana_saw_fourier}
\end{align}
with $ g_{a, n} = J_a (-i)^n I_n(A_a(\bm{Q})) e^{in\beta_a} $.
Since $ I_{-n}(z) = I_n(z) $ for real $ z $, the coefficients satisfy $ g_{a, n}^{*} = g_{a, -n} $, which ensures the hermiticity of $ \hat{H}(t) $ through $ \qty(\hat{H}^{(n)})^{\dagger} = \hat{H}^{(-n)} $.
Details of the modified Bessel functions and the Jacobi--Anger expansion are summarized in Appendix~\ref{app:Bessel_function}.
More generally, when the SAW wavelength is comparable to the lattice constant, one can derive a Hamiltonian of the same form as Eq.~\eqref{eq:Kitaev_honeycomb_majorana_saw_fourier} by replacing $ g_{a, n} $ with $ g^{\text{exact}}_{a, n} $, as shown in Appendix~\ref{app:Exact_Fourier_Coefficients}.

\section{Quasienergy band structure \label{section:Quasienergy_band_structure}}
The Hamiltonian in Eq.~\eqref{eq:Kitaev_honeycomb_majorana_saw_fourier} breaks spatial translation symmetry owing to the spatial modulation induced by the SAW.
However, it retains a pure time-translation symmetry and a mixed space-time translation symmetry.
Such a system is known as a space-time crystal~\cite{Xu-Wu-2018, Gao-Niu-2021, Peng-2022, Gao-Niu-2022, Wang-Wan-2022, Melkani-Paulose-2025, Chenhang-Wu-2026, Zhang-Cao-Qian-Yuan-Zhang-2025, Tong-Zhang-Li-Zhang-Qiu-2026} and can be diagonalized by applying the generalized Floquet--Bloch theory for space-time crystals~\cite{Xu-Wu-2018, Gao-Niu-2021, Peng-2022, Gao-Niu-2022}.
In this section, we therefore first briefly review how to diagonalize the Hamiltonian of a space-time crystal and then present the quasienergy band structure and topological properties of SAW-driven fermions on the honeycomb lattice.

\begin{figure*}[t!]
    \centering
    \includegraphics[width=0.7\textwidth]{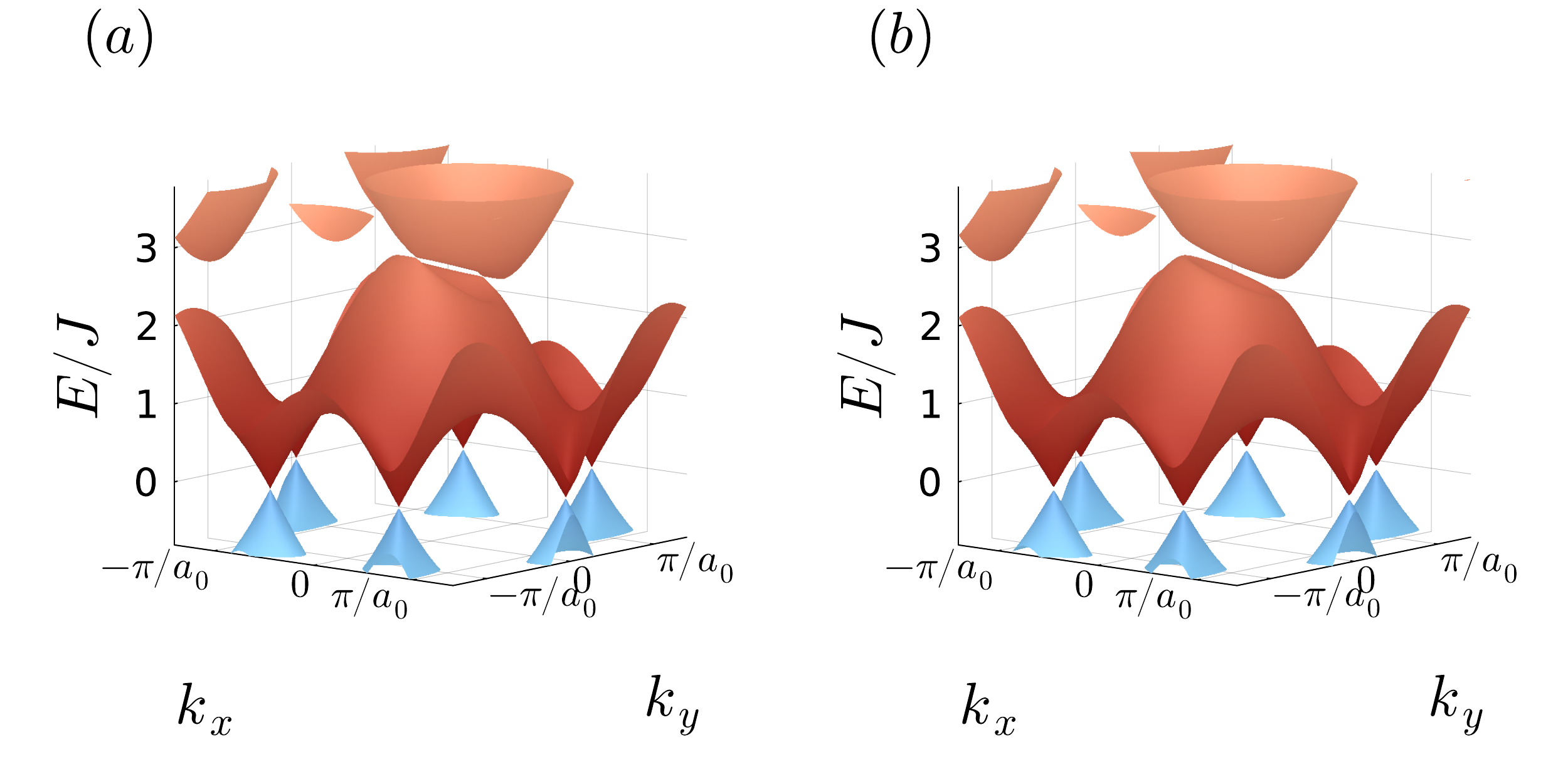}
    \caption{Bulk quasienergy band structure for (a) a linearly polarized SAW ($\phi_x = \phi_y = 0$) and (b) a circularly polarized SAW ($\phi_x = 0$, $\phi_y = \pi/2$).
    The parameters are $J_x = J_y = J_z = J$, $\beta = 1$, $\Omega = 5.4J$, $u_{0x}/a_0 = u_{0y}/a_0 = 1/\sqrt{3}$, and $Q_x a_0 = Q_y a_0 = 2\pi/10$.
    The Sambe space is truncated at $|m| \leq M$ with $M = 3$.}
    \label{fig:band_structure}
\end{figure*}

\begin{figure*}[t!]
    \centering
    \includegraphics[width=\textwidth]{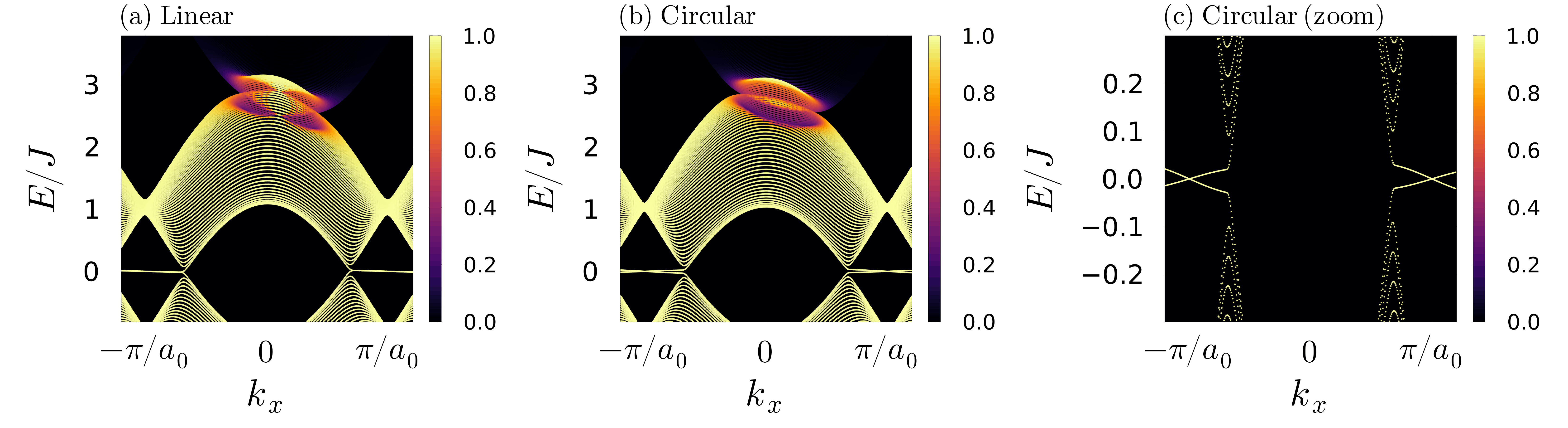}
    \caption{Quasienergy band structure in a cylinder geometry with open boundaries along the $y$ direction ($N_y = 50$ unit cells, zigzag edges) and periodic boundaries along the $x$ direction.
    (a) Linearly polarized SAW. (b) Circularly polarized SAW. (c) Enlarged view of (b) around $E = 0$, showing the chiral edge states traversing the gap.
    The color scale represents the time-averaged spectral function.
    Other parameters are the same as in Fig.~\hyperref[fig:band_structure]{\ref*{fig:band_structure}}.}

    \label{fig:cylinder_geometry}
\end{figure*}

\subsection{Brief review of the generalized Floquet--Bloch theory for space-time crystals \label{subsec:Floquet_Bloch_theory_for_oblique_space_time_crystals}}
We consider a $d$-dimensional system driven by a time-periodic and spatially inhomogeneous perturbation. In the absence of the potential, the primitive lattice vectors are given by $ \bm{a}_i \ (i = 1,2, \cdots, d) $, and a Bravais lattice vector is written as a linear combination of $ \bm{a}_i $. We denote the single-particle Hamiltonian by $ H(\hat{\bm{r}}, \hat{\bm{p}}, t) $. The system becomes a space-time crystal when the following translation symmetries are satisfied~\cite{Xu-Wu-2018, Gao-Niu-2021, Peng-2022, Gao-Niu-2022}:
\begin{align}
  &H(\hat{\bm{r}}, \hat{\bm{p}}, t + T) = H(\hat{\bm{r}}, \hat{\bm{p}}, t), \notag \\
  &H\qty(\hat{\bm{r}} + \bm{a}_i, \hat{\bm{p}}, t + \frac{\bm{Q} \cdot \bm{a}_i}{\Omega}) = H(\hat{\bm{r}}, \hat{\bm{p}}, t),
\end{align}
where $ \Omega = 2\pi/T $ is the frequency, and the wave vector $ \bm{Q} $ need not be commensurate with the reciprocal lattice.
Owing to these symmetries, the Hamiltonian can be expanded as
\begin{align}
  H(\hat{\bm{r}}, \hat{\bm{p}}, t) = \sum_{n \in \mathbb{Z}} e^{in\qty(\bm{Q} \cdot \hat{\bm{r}} - \Omega t)} H_n(\hat{\bm{r}}, \hat{\bm{p}}),
\end{align}
where each Fourier component $ H_n(\hat{\bm{r}}, \hat{\bm{p}}) $ has the same translation symmetry as the undriven system, i.e., $ H_n(\hat{\bm{r}} + \bm{a}_i, \hat{\bm{p}}) = H_n(\hat{\bm{r}}, \hat{\bm{p}}) $.
In the second-quantized form, taking the matrix elements of $ H(\hat{\bm{r}}, \hat{\bm{p}}, t) $ between the Wannier states $ \ket{w_{\bm{R}}} $, the Hamiltonian can be written as~\cite{Peng-2022}
\begin{align}
  \hat{H}(t) &= \sum_{\bm{R}, \bm{R}'} \hat{w}_{\bm{R}}^{\dagger} H_0(\bm{R} - \bm{R}') \hat{w}_{\bm{R}'} \notag \\
  &+ \sum_{\bm{R}, \bm{R}'}  \sum_{n \neq 0} e^{in\qty(\bm{Q} \cdot \bm{R} - \Omega t)} \hat{w}_{\bm{R}}^{\dagger} H_n(\bm{R} - \bm{R}') \hat{w}_{\bm{R}'}. \label{eq:oblique_space_time_crystal_hamiltonian}
\end{align}
Introducing the Fourier transform of the Wannier operators, $ \hat{\psi}_{\bm{k}} $, the Hamiltonian in Eq.~\eqref{eq:oblique_space_time_crystal_hamiltonian} can be block diagonalized as
\begin{align}
  \hat{H}(t) = \sum_{\bm{k}}
  \qty[
    \hat{\psi}_{\bm{k}}^{\dagger}  H_0(\bm{k})  \hat{\psi}_{\bm{k}}
    + \sum_{n \neq 0} \hat{\psi}_{\bm{k}_n}^{\dagger} H_n(\bm{k})  \hat{\psi}_{\bm{k}} e^{-in\Omega t}
  ],
\end{align}
where we have introduced the shorthand $\bm{k}_n \equiv \bm{k} + n\bm{Q}$ (so that $\bm{k}_0 = \bm{k}$), and indices for the internal degrees of freedom are omitted for simplicity.
Using the Fourier components of the Hamiltonian matrix, one can construct the Sambe-space Hamiltonian that transforms the time-dependent Schr\"odinger equation into a time-independent eigenvalue problem as~\cite{Sambe-1973, Peng-2022}
\begingroup
\setlength{\arraycolsep}{4pt}
\begin{align}
  &{\mathcal{H}}(\bm{k}, \bm{Q}) - {\mathcal{M}} \Omega \notag \\
  &= \begin{pmatrix}
    \ddots & H_{1}^{\dagger}(\bm{k}_{-2})  & \\
    & H_{0}(\bm{k}_{-1})+\Omega
      & H_{1}^{\dagger}(\bm{k}_{-1})  \\
    & H_{1}(\bm{k}_{-1})
      & H_{0}(\bm{k}_{0})
      & H_{1}^{\dagger}(\bm{k}_{0}) \\
    &
      & H_{1}(\bm{k}_{0})
      & H_{0}(\bm{k}_{1})-\Omega &  \\
    & & & H_{1}(\bm{k}_{1}) & \ddots \\
  \end{pmatrix}, \label{eq:TB_Sambe_Hamiltonian}
\end{align}
\endgroup
and the quasienergy spectrum is obtained by diagonalizing Eq.~\eqref{eq:TB_Sambe_Hamiltonian}.
Using the identity $  {H}^{\dagger}_n(\bm{k}) = {H}_{-n}(\bm{k}_n) $ and setting $ \bm{Q} = \bm{0} $, one finds that the Sambe-space Hamiltonian in Eq.~\eqref{eq:TB_Sambe_Hamiltonian} reduces to the conventional Sambe-space Hamiltonian~\cite{Gomez-Leon-Platero-2013,Oka-Kitamura-2019}.
For the numerical calculations, we retain Floquet sectors with indices $m=-M,\ldots,M$. We refer to the resulting finite matrix as the truncated Sambe-space Hamiltonian.

\begin{figure*}[t!]
  \centering
  \includegraphics[width=\textwidth]{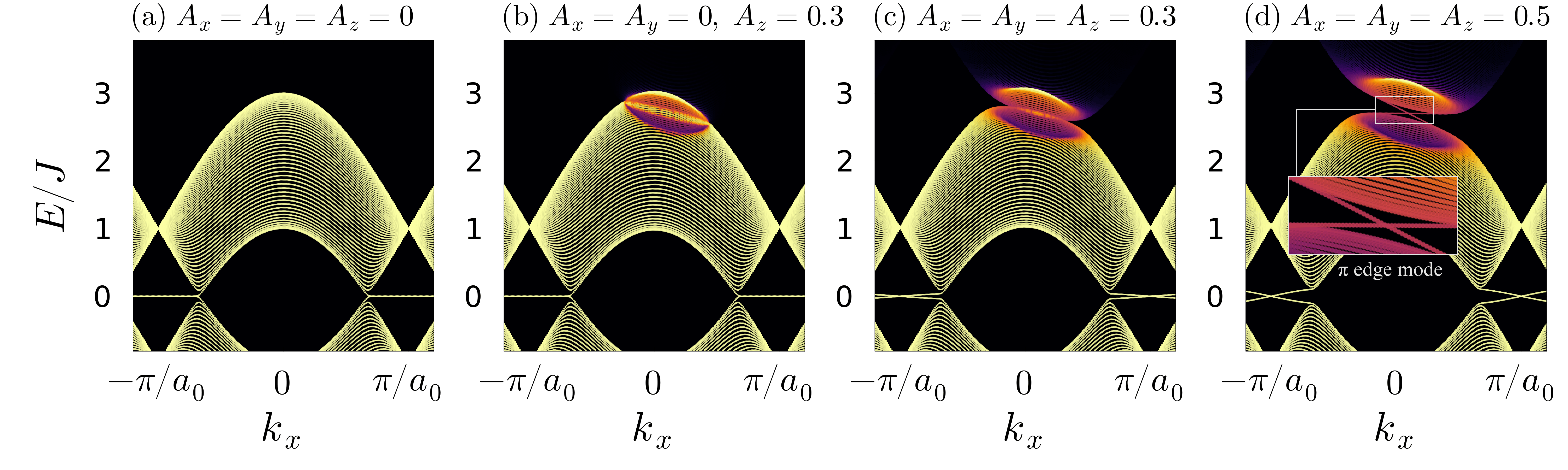}
  \caption{Quasienergy band structures in a cylinder geometry for various values of $ A_a $, demonstrating the evolution of edge states. (a) $ A_x = A_y = A_z = 0 $. (b) $ A_x = A_y = 0,\, A_z = 0.3 $. (c) $ A_x = A_y = A_z = 0.3 $. (d) $ A_x = A_y = A_z = 0.5 $. Other parameters are the same as in Fig.~\hyperref[fig:band_structure]{\ref*{fig:band_structure}}.}
  \label{fig:Anomalous_confirm}
\end{figure*}

\subsection{Bulk band structure \label{subsec:Quasienergy_band_structure_PBC}}

We first calculate the bulk quasienergy band structures for both linearly and circularly polarized SAWs, as shown in Fig.~\hyperref[fig:band_structure]{\ref*{fig:band_structure}}.
For the linearly polarized SAW, the band structure remains gapless at the two Dirac points, whereas for the circularly polarized SAW, a small but nonzero gap opens at the two Dirac points.
In both cases, the finite wave vector $ \bm{Q} $ shifts the Dirac points away from the $ K $ and $ K' $ points of the undriven system and tilts the quasienergy band structure.

We next numerically compute the Chern numbers of the quasienergy bands for both polarizations~\cite{Fukui-2005}. For the linearly polarized SAW, the Chern number cannot be defined because the bands are gapless. 
In contrast, for the circularly polarized SAW, the lowest and highest bands of the truncated Sambe-space Hamiltonian carry Chern numbers $-1$ and $+1$, respectively. All other bands of this Hamiltonian have zero Chern number.
This result suggests that the circularly polarized SAW realizes an anomalous Floquet phase, in which chiral edge states traverse the bulk gap even though the Chern number is zero~\cite{Rudner-2013}.

\subsection{Band structure with edges \label{subsec:Quasienergy_band_structure_OBC}}

To examine the chiral edge states directly, we compute the quasienergy band structure in a cylinder geometry for the circularly polarized SAW, as shown in Fig.~\hyperref[fig:cylinder_geometry]{\ref*{fig:cylinder_geometry}(b)}.
We find chiral edge states traversing the gap around $ E(\bm{k}) = 0 $ ($0$ gap), whereas no chiral edge states are visible around $ E(\bm{k}) = \Omega/2 $ ($\pi$ gap).
In the following, we argue that the chiral edge modes in the $\pi$ gap are not truly absent but rather hidden owing to the weakness of the inter-Floquet-sector coupling.

To see this, we first qualitatively consider the necessary conditions for the emergence of the chiral edge modes in the $\pi$ gap, which we refer to below as $\pi$ edge modes.
In Floquet theory, the Hamiltonian component with Fourier index $ n\ (\neq 0) $ can be interpreted as an interlayer coupling between the $ 0 $- and $n$-phonon sectors~\cite{Oka-Kitamura-2019}.
As $ \Omega $ decreases, the band in the $(n+1)$-phonon sector approaches that in the $n$-phonon sector, and band touching occurs below a critical value of $ \Omega $.
If $ H^{(\pm 1)} $ is sufficiently large, the two bands hybridize and repel each other, opening an additional gap at the zone boundary of the energy--momentum Brillouin zone.
This gap can host $\pi$ edge modes.

In our model, the Fourier component $ H^{(n)} $ is proportional to $ I_n(A_a(\bm{Q})) $, where $ I_n(z) $ is the modified Bessel function shown in Fig.~\hyperref[fig:Bessel_functions]{\ref*{fig:Bessel_functions}(b)} and $ A_a $ is defined in Eq.~\eqref{eq:A_a_B_a_beta_a}.
For a circularly polarized SAW whose wavelength is much longer than the lattice constant, $ A_a(\bm{Q}) = \frac{2u_0\beta}{\abs{\bm{\delta}_a}} \sin\qty(\frac{\bm{Q} \cdot \bm{\delta}_a}{2}) $ is small, and thus $ I_n(A_a(\bm{Q})) $ is small for $ n \neq 0 $.
Therefore, the indirect band gap between the $n$- and $(n+1)$-phonon sectors does not open, although the direct band gap remains open, so that the Chern number is still well defined in terms of the projector onto each isolated band.
Consequently, in the band structure shown in Fig.~\hyperref[fig:cylinder_geometry]{\ref*{fig:cylinder_geometry}(b)}, no $\pi$ edge modes connecting the lower and upper bands belonging to different phonon sectors are visible.

In contrast, Refs.~\cite{Kitagawa-2010, Fulga-Maksymenko-Rieder-Lindner-Berg-2019} show that clock-type periodic driving, which can be regarded as an extreme limit of our model, can host $\pi$ edge modes when $ H^{(\pm 1)} $ exceeds a certain threshold.
We therefore examine whether $\pi$ edge modes can be induced in our model when $A_a$ is artificially increased.
To this end, we consider essentially the same model as above, with the only difference being that $A_a$ is treated as an externally tunable parameter.
Applying the same procedure, we obtain the band structures in a cylinder geometry for several values of $ A_a $, as shown in Fig.~\hyperref[fig:Anomalous_confirm]{\ref*{fig:Anomalous_confirm}}.
Figures~\hyperref[fig:Anomalous_confirm]{\ref*{fig:Anomalous_confirm}(a)} and \hyperref[fig:Anomalous_confirm]{\ref*{fig:Anomalous_confirm}(b)} correspond to the cases of vanishing $ A_a $ ($ A_a = 0 $) and anisotropic $ A_a $ ($ A_x = A_y = 0,\, A_z = 0.3 $), respectively, where no edge states appear in either the $0$ gap or the $\pi$ gap. 
Figure~\hyperref[fig:Anomalous_confirm]{\ref*{fig:Anomalous_confirm}(c)} shows the case of small but isotropic $ A_a $ ($ A_a = 0.3 $), where only the $0$ edge mode appears in the $0$ gap, while no
edge states appear in the $\pi$ gap.
Figure~\hyperref[fig:Anomalous_confirm]{\ref*{fig:Anomalous_confirm}(d)} shows the case of large and isotropic $ A_a $ ($ A_a = 0.5 $), where edge states appear in both gaps.
Notably, the result in Fig.~\hyperref[fig:Anomalous_confirm]{\ref*{fig:Anomalous_confirm}(c)} is similar to that in Fig.~\hyperref[fig:cylinder_geometry]{\ref*{fig:cylinder_geometry}(b)}.

We also compute the Chern numbers for the parameter sets in Fig.~\hyperref[fig:Anomalous_confirm]{\ref*{fig:Anomalous_confirm}}.
For Figs.~\hyperref[fig:Anomalous_confirm]{\ref*{fig:Anomalous_confirm}(a)} and \hyperref[fig:Anomalous_confirm]{\ref*{fig:Anomalous_confirm}(b)}, the Chern numbers cannot be defined because the bands are gapless.
For Figs.~\hyperref[fig:Anomalous_confirm]{\ref*{fig:Anomalous_confirm}(c)} and \hyperref[fig:Anomalous_confirm]{\ref*{fig:Anomalous_confirm}(d)}, in contrast, all bands have zero Chern number except for the lowest and highest Floquet replica bands. 
This is the same pattern as that obtained for the circularly polarized SAW in Sec.~\ref{subsec:Quasienergy_band_structure_PBC}, except that the signs of the nonzero Chern numbers are reversed.
The Chern number of the lowest band is $+1$ in Figs.~\hyperref[fig:Anomalous_confirm]{\ref*{fig:Anomalous_confirm}(c)} and \hyperref[fig:Anomalous_confirm]{\ref*{fig:Anomalous_confirm}(d)}, and $-1$ for the circularly polarized SAW in Fig.~\hyperref[fig:cylinder_geometry]{\ref*{fig:cylinder_geometry}(b)}.
The edge modes in Figs.~\hyperref[fig:Anomalous_confirm]{\ref*{fig:Anomalous_confirm}(c)} and \hyperref[fig:Anomalous_confirm]{\ref*{fig:Anomalous_confirm}(d)} therefore have opposite chirality to the $0$ edge modes shown in Fig.~\hyperref[fig:cylinder_geometry]{\ref*{fig:cylinder_geometry}(b)}.

Since the Chern numbers for the circularly polarized SAW [Fig.~\hyperref[fig:band_structure]{\ref*{fig:band_structure}(b)}] match those of Figs.~\hyperref[fig:Anomalous_confirm]{\ref*{fig:Anomalous_confirm}(c)} and \hyperref[fig:Anomalous_confirm]{\ref*{fig:Anomalous_confirm}(d)} up to an overall sign, we expect that the circularly polarized SAW also hosts $\pi$ edge modes, even though these edge states in the $\pi$ gap are hidden owing to the weakness of the inter-Floquet-sector coupling.
This result further suggests that the circularly polarized SAW can realize an anomalous Floquet phase.

As a remark on the parameter choices in Fig.~\hyperref[fig:Anomalous_confirm]{\ref*{fig:Anomalous_confirm}}, note that the values of $ A_a $ in Fig.~\hyperref[fig:cylinder_geometry]{\ref*{fig:cylinder_geometry}(b)} are $ A_x = 0.49,\, A_y = -0.13,\, A_z = -0.36 $, and that they approximately sum to zero.
This is not accidental: in the long-wavelength regime, $ A_a \simeq \sqrt{3} u_0 \beta\, \bm{Q} \cdot \bm{\delta}_a / a_0 $, and hence $ \sum_a A_a \simeq 0 $ follows from $ \sum_a \bm{\delta}_a = \bm{0} $.
Consequently, the isotropic configurations $ A_x = A_y = A_z \neq 0 $ in Figs.~\hyperref[fig:Anomalous_confirm]{\ref*{fig:Anomalous_confirm}(c)} and \hyperref[fig:Anomalous_confirm]{\ref*{fig:Anomalous_confirm}(d)}, as well as the configuration in Fig.~\hyperref[fig:Anomalous_confirm]{\ref*{fig:Anomalous_confirm}(b)}, cannot be realized by a long-wavelength SAW alone.

\subsection{Realization of the anomalous Floquet phase \label{subsec:Realization_of_the_anomalous_Floquet_phase}}

In Secs.~\ref{subsec:Quasienergy_band_structure_PBC} and \ref{subsec:Quasienergy_band_structure_OBC}, we argued that circularly polarized SAWs induce an anomalous Floquet phase.
Here, we provide further evidence that this phase is realized.
To make the following discussion clear, we first recall the definition of an anomalous Floquet phase~\cite{Rudner-2013}.
A two-dimensional periodically driven system without time-reversal symmetry hosts an anomalous Floquet phase if the Chern numbers of all bulk bands are zero while chiral edge states still traverse the bulk gap around quasienergy $\epsilon$, where these edge states are characterized by a three-dimensional winding number $ W_3[U_{\epsilon}] $ of the time-evolution operator.
In this case, the following two identities hold~\cite{Rudner-2013}:
\begin{align}
  &n_{\text{edge}}(\epsilon) 
  = W_3[U_{\epsilon}], \label{eq:edge_winding} \\
  &W_3[U_{\epsilon}] - W_3[U_{\epsilon'}] 
  = C_{\epsilon\epsilon'}, \label{eq:winding_diff_chern}
\end{align}
where $ n_{\text{edge}}(\epsilon) $ is the number of chiral edge states traversing the gap around quasienergy $\epsilon$, and $ C_{\epsilon\epsilon'} $ denotes the sum of the Chern numbers of all bulk bands that lie between $\epsilon'$ and $\epsilon$ $(\epsilon' < \epsilon)$.
Equation~\eqref{eq:edge_winding} is the bulk-edge correspondence in anomalous Floquet phases, and Eq.~\eqref{eq:winding_diff_chern} relates the winding numbers of two different gaps.
In our numerical calculations, we use the truncated Sambe-space Hamiltonian introduced in Sec.~\ref{subsec:Floquet_Bloch_theory_for_oblique_space_time_crystals} to evaluate the Chern number.
For a Floquet system, the sum of the Chern numbers of all bands below a given gap is not defined, because quasienergy is defined only modulo $\Omega$ and there is no lowest band.
By contrast, the truncated Sambe-space Hamiltonian is a static Hamiltonian whose spectrum is bounded from below.
We label its bands by $\nu = 1, 2, \dots$ from lowest to highest quasienergy at each $\bm{k}$, which is well defined as long as the direct gaps remain open, and denote by $C_{\nu}$ the Chern number of band $\nu$.
The bulk-edge correspondence of static systems then gives
\begin{align}
  n_{\text{edge}}(\epsilon) = \sum_{\nu=1}^{N_{\epsilon}} C_{\nu}, \label{eq:edge_sum_chern}
\end{align}
where $N_{\epsilon}$ is the number of bands below the gap around quasienergy $\epsilon$, and the sum includes the replica bands near the truncation boundary.
Equation~\eqref{eq:edge_sum_chern} is the bulk-edge correspondence for the truncated Sambe-space Hamiltonian.

We now examine whether the circularly polarized SAW realizes an anomalous Floquet phase.
In a space-time crystal, however, the winding number $W_3[U_\epsilon]$ cannot be defined directly, because the momentum transfer $n\bm{Q}$ prevents us from writing the time-evolution operator in the $(\bm{k},t)$ representation $U(\bm{k},t)$.
A rigorous characterization based on Eq.~\eqref{eq:edge_winding} is therefore not available.
Equation~\eqref{eq:edge_sum_chern} remains valid in a space-time crystal~\cite{Peng-2022}, and we use it to identify the phase.
All bands in our model have zero Chern number except for the lowest and highest replica bands.
Numerically, we find $C_1 = -1$ for the lowest band, so that $\sum_{\nu=1}^{N_0} C_{\nu} = \sum_{\nu=1}^{N_{\Omega/2}} C_{\nu} = -1$.
As for the edge states, we showed in Sec.~\ref{subsec:Quasienergy_band_structure_OBC} that chiral edge modes traverse both the $0$ and $\pi$ gaps, although the $\pi$ edge mode is hidden in Fig.~\hyperref[fig:cylinder_geometry]{\ref*{fig:cylinder_geometry}(b)} due to the weak inter-Floquet-sector coupling.
We count chiral edge modes localized at the $+y$ boundary as positive (negative) when they propagate in the $-x$ ($+x$) direction.
In the $0$ gap, the edge mode at the $+y$ boundary propagates in the $+x$ direction, yielding $n_{\text{edge}}(0) = -1$.
This agrees with Eq.~\eqref{eq:edge_sum_chern}, and the existence of the hidden $\pi$ edge mode is consistent with $\sum_{\nu=1}^{N_{\Omega/2}} C_{\nu} \neq 0$.
Since all bands except the lowest and highest replica bands have zero Chern number while both gaps host chiral edge modes, we conclude that the circularly polarized SAW realizes an anomalous Floquet phase.

\section{Effective Model \label{sec:Effective_model}}

In the previous section, we numerically demonstrated that a circularly polarized SAW opens a gap at the Dirac points and induces chiral edge states around zero quasienergy. To identify the microscopic origin of this gap, we use a high-frequency expansion to derive an effective static Hamiltonian that captures the topological properties of the SAW-driven system and identifies the induced hopping processes.

The van Vleck expansion is a systematic high-frequency expansion in powers of $\Omega^{-1}$ that separates the slow effective dynamics from the micromotion within each driving period. The resulting effective Hamiltonian is static and, unlike the Floquet Hamiltonian obtained from the Floquet--Magnus expansion, does not depend on the choice of the initial time. Its leading term is the time-averaged Hamiltonian, and the first-order correction in $\Omega^{-1}$ accounts for virtual transitions between different Floquet sectors. Up to this order, the effective Hamiltonian 
is given by~\cite{Kitagawa-2011, Eckardt-Anisimovas-2015, Bukov-DAlessio-Polkovnikov-2015, Mikami-2016, Oka-Kitamura-2019}
\begin{align}
  \hat{{H}}^{(\text{vV})}_{\text{eff}} = \hat{H}^{(0)} + \sum_{n \neq 0} \frac{[\hat{H}^{(-n)}, \hat{H}^{(n)}]}{2n\Omega} + \mathcal{O}(\Omega^{-2}). \label{eq:van_Vleck_expansion}
\end{align}
Inserting Eq.~\eqref{eq:Kitaev_honeycomb_majorana_saw_fourier} into the van Vleck expansion, we obtain the effective Hamiltonian up to first order in $ \Omega^{-1} $ as
\begin{widetext}
\begin{align}
  \hat{{H}}^{(\text{vV})}_{\text{eff}}
  & = \sum_{a = x, y, z} \sum_{\ev{i,j}\in a} g_{a,0} \qty(\hat{c}^{\dagger}_i \hat{c}_j + \text{H.c.}) \notag \\
  & \quad - \sum_{\ev{\ev{i, j}}} \Biggl\{ \frac{2iJ_aJ_b}{\Omega}
    \sum_{n = 1}^{\infty} \frac{1}{n} I_n(A_a) I_n(A_b)
    \sin\qty[n\bm{Q}\cdot\frac{\bm{R}_i-\bm{R}_j}{2} + n(\beta_a-\beta_b)]
    \hat{c}^{\dagger}_i \hat{c}_j + \text{H.c.} \Biggr\}
  + \mathcal{O}(\Omega^{-2}), \label{eq:graphene_saw_effective_full}
\end{align}
\end{widetext}
where the sum over $ \ev{\ev{i, j}} $ includes next-nearest-neighbor hopping and $ k $ is the intermediate site, with bonds $ (i,k) $ and $ (k,j) $ of types $ a $ and $ b $, respectively. The coefficient follows from the complex-fermion commutator $ [\hat{c}^{\dagger}_i\hat{c}_j,\hat{c}^{\dagger}_k\hat{c}_l] = \delta_{jk}\hat{c}^{\dagger}_i\hat{c}_l - \delta_{li}\hat{c}^{\dagger}_k\hat{c}_j $.
In the linearly polarized SAW case, $ \beta_a $ is either $ 0 $ or $ \pi $, so $ \sin[n(\beta_a-\beta_b)] $ vanishes and no Haldane mass term emerges at order $ \Omega^{-1} $. The next-nearest-neighbor term can still produce a momentum-dependent energy shift that is identical on both sublattices.
For circular polarization, $ \beta_a $ is the angle of $ \bm{\delta}_a $, so the phase differences between distinct bond types are $ \pm 2\pi/3 $ modulo $ 2\pi $. The contribution proportional to $ \cos[n\bm{Q}\cdot(\bm{R}_i-\bm{R}_j)/2]\sin[n(\beta_a-\beta_b)] $ gives a Haldane-type hopping~\cite{Haldane-1988, Kitagawa-2011}. Its dependence on $ \bm{u}_0 $, $ \bm{Q} $, and $ \Omega $ allows experimental control of the Haldane mass.

\begin{figure}[t!]
  \centering
  \includegraphics[width=\columnwidth]{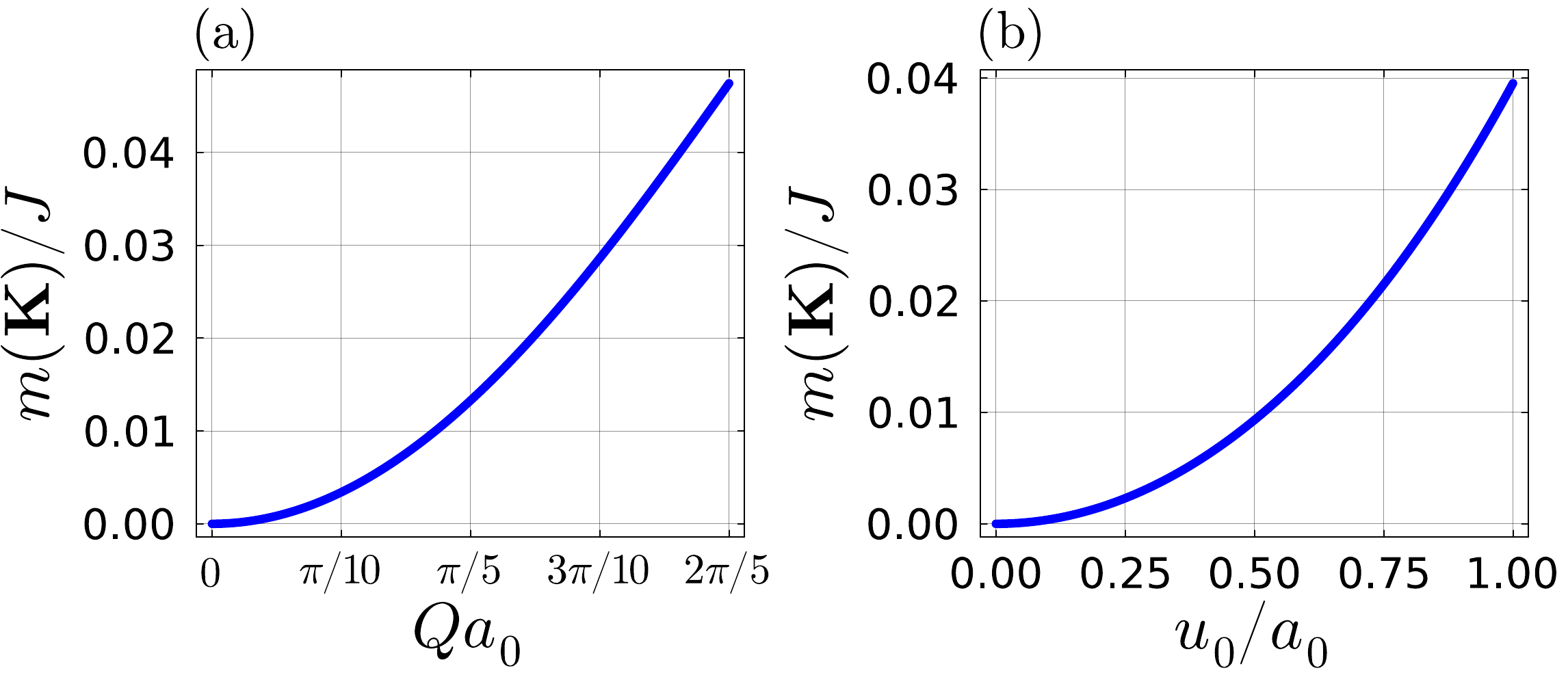}
  \caption{Haldane mass $ m(K) $ induced by a circularly polarized SAW evaluated at the $ \bm{K} $ point. The SAW amplitude and wave vector are parameterized as $ \bm{u}_0 = u_0 (\cos\theta,\, \sin\theta) $ and $ \bm{Q} = Q (\cos\theta,\, \sin\theta) $, respectively. (a) $ m(\bm{K}) $ as a function of the wave vector $ Q a_0 $ at fixed amplitude $ u_{0x}/a_0 = u_{0y}/a_0 = 1/\sqrt{3} $. (b) $ m(\bm{K}) $ as a function of the amplitude $ u_0/a_0 $ at fixed wave vector $ Q_x a_0 = Q_y a_0 = 2\pi/10 $. Other parameters are set to $ J_x = J_y = J_z = J $, $ \beta = 1 $, $ \theta = \pi/4 $, and $ \Omega = 5.4J $.
  }
  \label{fig:Haldane_mass_value}
\end{figure}

After the Fourier transformation, the second term in Eq.~\eqref{eq:graphene_saw_effective_full} becomes $ d_0(\bm{k})\mathbb{I}_2 + m(\bm{k})\sigma^z $, where $ d_0(\bm{k}) $ merely shifts energies and $ m(-\bm{k}) = -m(\bm{k}) $.
Figure~\hyperref[fig:Haldane_mass_value]{\ref*{fig:Haldane_mass_value}} shows the value of $m(\bm{k})$ at the $\bm{k} = K$ point as a function of $u_0$ and $Q$, with $\bm{u}_0 = u_0\qty(\cos\theta,\ \sin\theta)$ and $\bm{Q} = Q\qty(\cos\theta,\ \sin\theta)$ being the amplitude and wave vector of the SAW.
This figure indicates that the Haldane mass term increases with both the wave vector $ Q $ and the amplitude $ u_0 $ of the SAW.

\section{Applications to Graphene and Kitaev Quantum Spin Liquids \label{sec:Applications}}

We now discuss applications of the general framework developed in the preceding sections to graphene and Kitaev quantum spin liquids.

\begin{table}[t]
\caption{Typical parameter values for graphene and $\alpha$-RuCl$_3$, together with the SAW velocity.}
\label{tab:parameters}
\begin{ruledtabular}
\begin{tabular}{lcc}
Parameter & Typical value & Reference \\
\hline
\multicolumn{3}{l}{Graphene} \\
Hopping integral $ \abs{t} $ & 2.8\,eV & \cite{Castro-2009-review} \\
Lattice constant $ a_0 $ & 2.46\,\AA & \cite{Castro-2009-review} \\
Fermi velocity $ v_{\text{Graphene}} $ & $9.06 \times 10^5$\,m/s & -- \\
\hline
\multicolumn{3}{l}{$\alpha$-RuCl$_3$} \\
Exchange coupling $  \abs{K} $ & 4.8--10.8\,meV & \cite{Matsuda-review-2025} \\
Lattice constant $ a_0 $ & 5.98\,\AA\ (at $T = 60\ \mathrm{K}$) & \cite{Cao-2016} \\
Fermi velocity $ v_{\text{Kitaev}} $ & $(1.89$--$4.25) \times 10^3$\,m/s & -- \\
\hline
SAW velocity $ v_{\text{SAW}} $ & $(2.7$--$5.8) \times 10^3$\,m/s & \cite{Mandal-Banerjee-2022, Nie-2023} \\
\end{tabular}
\end{ruledtabular}
\end{table}

\subsection{Graphene \label{subsec:Application_Graphene}}
Within the nearest-neighbor hopping model considered here, the Hamiltonian for graphene is
\begin{align}
  \hat{H}_{\text{Graphene}} = t\sum_{\ev{i,j}} \hat{c}^{\dagger}_i \hat{c}_j + \text{H.c.},
\end{align}
where $ t $ is the hopping integral. This Hamiltonian is equivalent to the one in Eq.~\eqref{eq:hamiltonian_graphene} with $J_a = t$, so the generalized Floquet--Bloch theory applies directly to SAW-driven graphene.
However, Table~\ref{tab:parameters} gives $v_{\text{SAW}} \ll v_{\text{Graphene}}$, so the strain profile varies slowly over the time that an electron takes to traverse one SAW wavelength.
Although Floquet theory is exact for any time-periodic Hamiltonian, it is most effective when $\hbar\Omega$ is large compared with the relevant electronic energy scales.
In this regime, only a few Floquet sectors are strongly coupled, and high-frequency expansions are valid.
In the opposite low-frequency regime, many Floquet sectors must be retained and numerous phonon-assisted resonances occur, making the Floquet description impractical.
For graphene, $\Omega/(v_{\text{Graphene}} Q) = v_{\text{SAW}}/v_{\text{Graphene}} \ll 1$, so the system lies in the low-frequency regime, to which the framework developed here is not well suited.

\subsection{Kitaev quantum spin liquids \label{subsec:Application_Kitaev}}

\begin{figure}[t]
    \centering
    \includegraphics[width=\columnwidth]{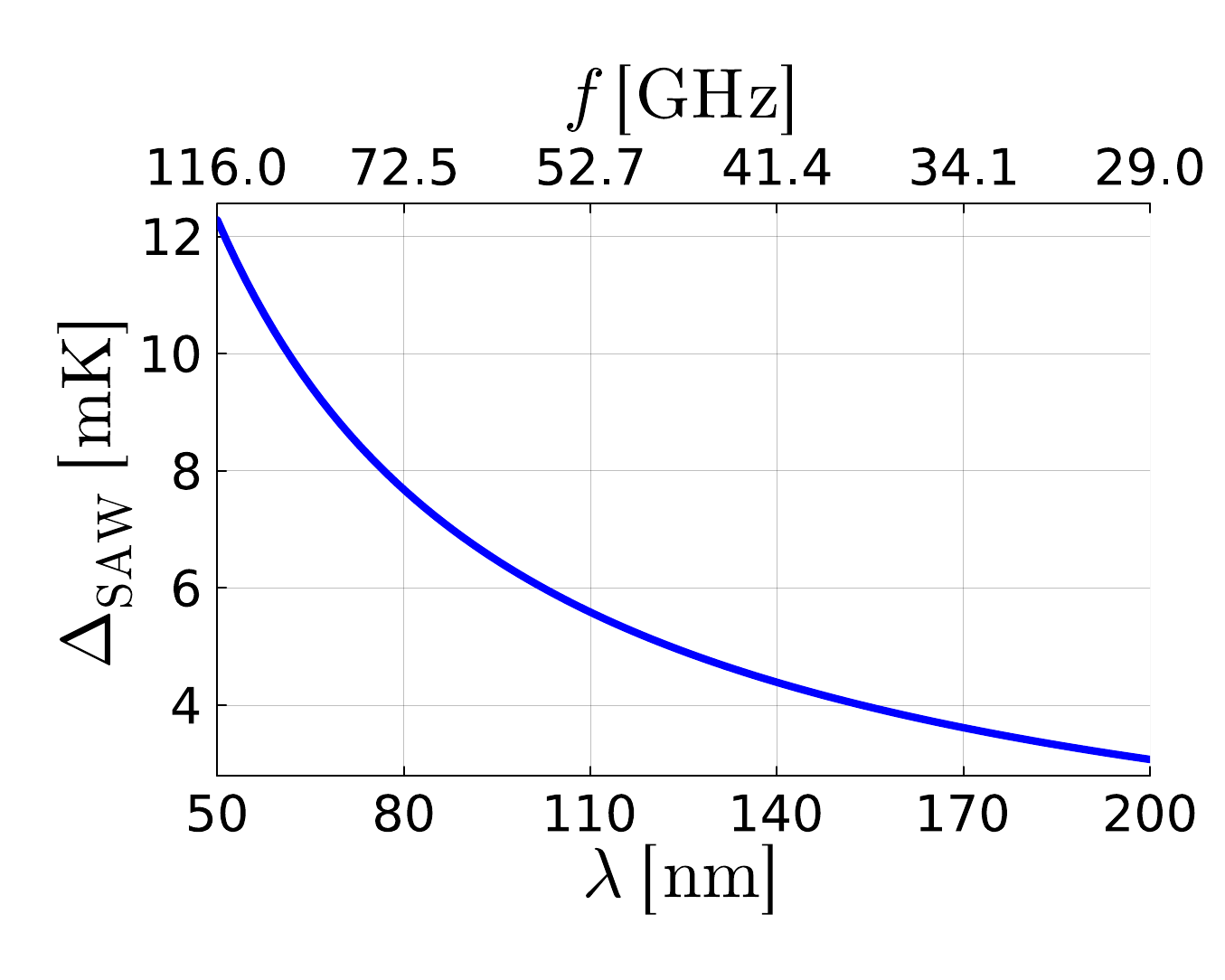}
    \caption{The estimation of the SAW-induced Majorana gap in $\alpha$-RuCl$_3$ in a realistic parameter regime. We use $K_x = K_y = K_z = 8.0\ \mathrm{meV}$, $a_0 = 5.98\ \text{\AA}$, and $v_{\text{SAW}} = 5.8 \times 10^3\ \mathrm{m/s}$ as typical values. We also use $u_{0x} = u_{0y} = a_0/10$ and $\beta = 1.0$, for instance.}
    \label{fig:Haldane_mass_vs_lambda_real_value_2}
\end{figure}

The Kitaev quantum spin liquid is an $ S = 1/2 $ quantum spin system defined on the honeycomb lattice with an anisotropic exchange interaction~\cite{Kitaev-2006}.
Kitaev showed that the spin degrees of freedom in this model can be fractionalized into itinerant Majorana fermions and $ \mathbb{Z}_2 $ fluxes (visons), so the Hamiltonian can be rewritten as that of noninteracting Majorana fermions on the honeycomb lattice under a $\mathbb{Z}_2$ gauge field
\begin{align}
    \hat{H}_{\text{Kitaev}} = \frac{i}{4}\sum_{a} \sum_{\ev{i, j} \in a} K_a \hat{u}_{ij}(a) \hat{c}_i \hat{c}_j,
\end{align}
where $ \hat{c}_i $ is a Majorana fermion operator, $ K_a $ is the Kitaev exchange coupling along the sublattice vector $ \bm{\delta}_a $, and $ \hat{u}_{ij}(a) $ is a $\mathbb{Z}_2$ gauge field defined on the bond.
For simplicity, we consider the ground state of the isotropic Kitaev quantum spin liquid where $ K_x = K_y = K_z = K $ and $ \hat{u}_{ij}(a) = +1 $ for all bonds.

As a representative candidate Kitaev magnet, we consider $\alpha$-RuCl$_3$, one of the most extensively studied materials in this context~\cite{Matsuda-review-2025}.
The typical parameter values for $\alpha$-RuCl$_3$ and the SAW velocity are summarized in Table~\ref{tab:parameters}, and one finds that the Fermi velocity in the Kitaev quantum spin liquid is comparable to the SAW velocity, $v_{\text{Kitaev}} \sim v_{\text{SAW}}$. Therefore, this framework---generalized Floquet--Bloch theory for space-time crystals---is suitable for analyzing Kitaev quantum spin liquids driven by the SAW.

We now estimate the magnitude of the SAW-induced Majorana gap in realistic experimental parameter regimes.
The effective Majorana Hamiltonian obtained by the van Vleck expansion and the resulting Majorana gap $ \Delta_{\text{SAW}} $ are derived in Appendix~\ref{app:Majorana_gap_Kitaev_QSL}.
Figure~\hyperref[fig:Haldane_mass_vs_lambda_real_value_2]{\ref*{fig:Haldane_mass_vs_lambda_real_value_2}} shows the frequency and wavelength dependence of the SAW-induced Majorana gap in units of kelvin.
We use $ v_{\text{SAW}} = 5.8 \times 10^{3}\ \mathrm{m/s}$ as the fastest SAW velocity, where the SAW wavelength $ \lambda $ is related to the SAW frequency $ f $ as $ v_{\text{SAW}} = f \lambda$.
Although the SAW-induced Majorana gap is smaller than the magnetic-field-induced Majorana gap ($\sim 10\,\mathrm{K}$)~\cite{Tanaka-2022, Imamura-2024}, it is still possible to open a gap in the Majorana spectrum, which is a significant result for the manipulation of Majorana fermions in Kitaev quantum spin liquids.

\section{Summary and Discussion \label{sec:Summary_and_Discussion}}

In this work, we investigated fermions on a honeycomb lattice driven by surface acoustic waves and demonstrated that circularly polarized SAWs open a gap at the Dirac points and induce chiral edge states, whereas linearly polarized SAWs leave the spectrum gapless.
Using a high-frequency expansion, we identified the microscopic origin of this gap as an effective next-nearest-neighbor Haldane mass term whose magnitude is tunable via the SAW amplitude, wave vector, and frequency.
We also showed, from the Chern numbers of the bulk bands and the Sambe-space bulk-edge correspondence in Eq.~\eqref{eq:edge_sum_chern}, that the system driven by circularly polarized SAWs realizes an anomalous Floquet phase when the SAW frequency is comparable to the bandwidth.
In this identification, however, we did not use the winding number $W_3[U_\epsilon]$ of the time-evolution operator, because the mixed spatial and temporal periodicities of a space-time crystal prevent us from using the $(\bm{k},t)$ representation $U(\bm{k},t)$ from which $W_3$ is calculated.
A route to a winding-number characterization is provided by Ref.~\cite{Graf-etal-2018}, which formulated the bulk-edge correspondence of two-dimensional Floquet topological insulators without assuming spatial translation invariance.
For a local, time-periodic lattice Hamiltonian whose one-period evolution operator $U(T)$ has a spectral gap at $e^{-i\epsilon T}$, they defined a bulk index $\mathcal{I}_B(\epsilon)$ as a real-space trace of the time evolution over one period, and an edge index $\mathcal{I}_E(\epsilon)$ that counts the charge pumped along the edge in one period.
They proved that $\mathcal{I}_B(\epsilon)=\mathcal{I}_E(\epsilon)$ and $\mathcal{I}_B(\epsilon')-\mathcal{I}_B(\epsilon)=c(P_{\epsilon,\epsilon'})$, where $c(P_{\epsilon,\epsilon'})$ is the noncommutative Chern number of the spectral projection of $U(T)$ onto the quasienergies between the two gaps. 
For translation-invariant systems, $\mathcal{I}_B(\epsilon)$ reduces to $W_3[U_\epsilon]$.
These relations are the real-space counterparts of Eqs.~\eqref{eq:edge_winding} and \eqref{eq:winding_diff_chern}.
Since a space-time crystal retains the discrete time-translation symmetry, this framework provides a natural basis for a winding-number definition of anomalous Floquet phases in space-time crystals.
Evaluating $\mathcal{I}_B(\epsilon)$ for the present model, relating it to the Sambe-space sum in Eq.~\eqref{eq:edge_sum_chern}, and treating gaps that are open only in the tilted energy--momentum Brillouin zone are left for future work.

We discussed applications of this framework to graphene and Kitaev quantum spin liquids and estimated the SAW-induced Majorana gap using parameters relevant to $\alpha$-RuCl$_3$.
Our analysis of the Kitaev quantum spin liquid shows that SAWs, which have recently been proposed as a probe of Majorana fermions~\cite{Zhu-2025}, can also open a gap in the charge-neutral Majorana spectrum.
However, the estimated gap is smaller than the magnetic-field-induced Majorana gap, and thus amplifying the SAW-induced gap remains an important challenge.
One possible direction is to exploit non-Kitaev interactions: in Kitaev materials such as $\alpha$-RuCl$_3$, the edge-sharing octahedral geometry gives rise to the Kitaev exchange coupling along with non-Kitaev interactions such as the Heisenberg and $ \Gamma $ interactions~\cite{Jackeli-Khaliullin-2009, Rau-etal-2014, Takagi-etal-2019-review}.
It would be interesting to explore whether the SAW-induced gap can be enhanced through the strain modulation of these interactions as well as by tuning the SAW parameters.

\medskip
\begingroup
\renewcommand{\addcontentsline}[3]{}
\begin{acknowledgments}
We are grateful to Ryotaro Sano for helpful discussions and for suggesting this problem to us.
We also thank Volker Karle for carefully reading the manuscript and for valuable comments and discussions.
N.I. is supported by the World-leading Innovative Graduate Study Program for Materials Research, Industry, and Technology (MERIT-WINGS) of the University of Tokyo.
This work was supported by JSPS KAKENHI (Grant Numbers JP23H04865, JP26K00634, JP26K00698, and JP26K00662), MEXT, Japan.

Claude Opus 5.5, GPT-6.1 Sol, and GPT-6 Astra were used to assist with manuscript preparation, including drafting and revising the text and preparing plotting scripts for the figures.
The authors take full responsibility for the contents of this paper.
\end{acknowledgments}
\endgroup

\appendix
\section{The Bessel and the Modified Bessel Functions \label{app:Bessel_function}}

\begin{figure}[b]
    \centering
    \includegraphics[width=\columnwidth]{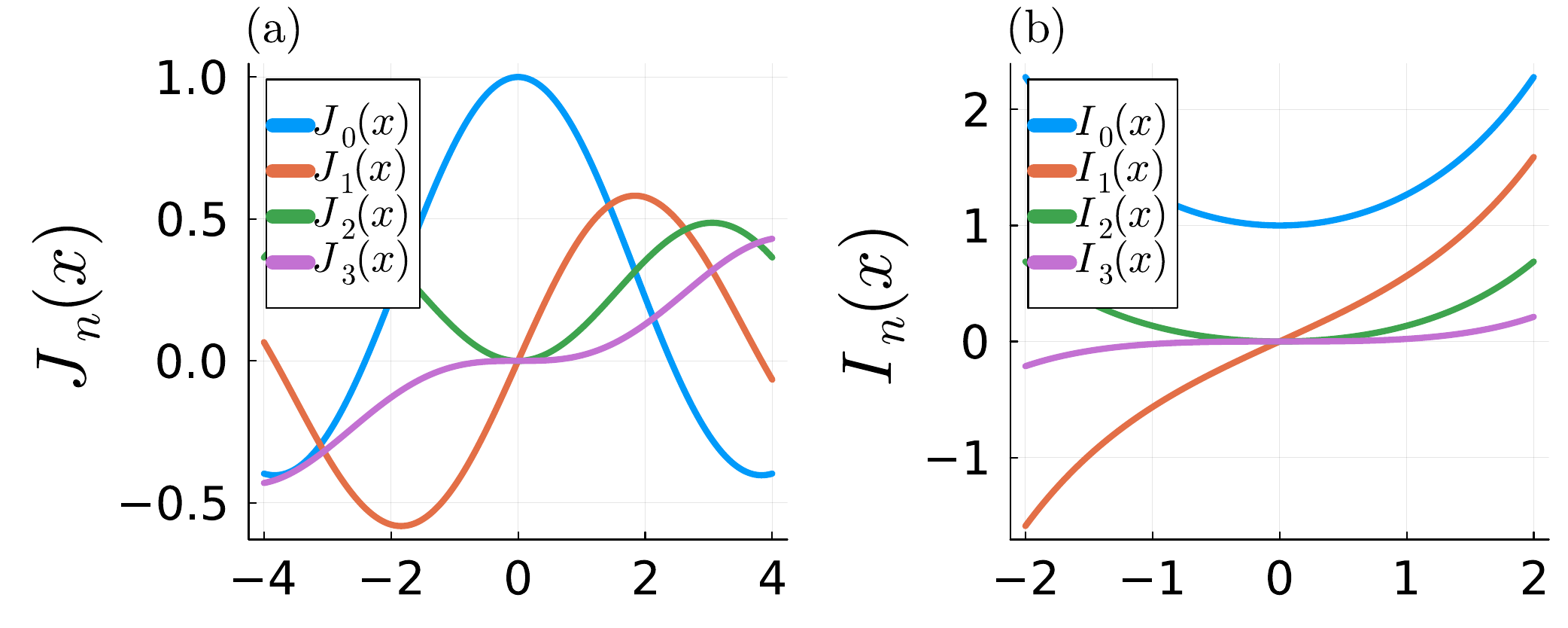}
    \caption{Behavior of the Bessel and the modified Bessel functions for $ n = 0,1,2,3$. (a) $ J_n(x) $. (b) $ I_n(x) $.}
    \label{fig:Bessel_functions}
\end{figure}

The Bessel function is defined as the solution of the Bessel differential equation
\begin{align}
x^2 \frac{d^2 y}{dx^2} + x \frac{dy}{dx} + (x^2 - n^2) y = 0,
\end{align}
and its explicit form is given by
\begin{align}
J_n (x) = \sum_{k = 0}^\infty \frac{(-1)^k}{k! \Gamma(k + n + 1)} \left( \frac{x}{2} \right)^{2k + n}. \label{eq:Bessel_function}
\end{align}
Here, $\Gamma(x)$ is the Gamma function and $ x $  is a real variable.

The modified Bessel function is defined as the Bessel function of an imaginary argument,
\begin{align}
I_n(z) = i^{-n} J_n(iz), \quad (z \in \mathbb{R}), \label{eq:modified_bessel_function}
\end{align}
and its explicit form is given by
\begin{align}
I_n (z) = \qty(\frac{z}{2})^n \sum_{k = 0}^\infty \frac{1}{k! \Gamma(k + n + 1)} \left( \frac{z}{2} \right)^{2k},
\end{align}
with $ z $ being a real variable.

The Jacobi--Anger expansions for the Bessel and the modified Bessel functions are given by
\begin{align}
    &e^{ix \sin \phi} = \sum_{n = -\infty}^\infty J_n(x) e^{in\phi}, \label{eq:jacobi_anger} \\
    &e^{z \sin \phi} = \sum_{n = -\infty}^\infty (-i)^n I_n(z) e^{in\phi}. \label{eq:jacobi_anger_modified}
\end{align}
To prove these formulas, we show the following identity: 
\begin{align}
  \exp\qty[\frac{x}{2}\qty(z - \frac{1}{z})] = \sum_{n = -\infty}^\infty J_n(x) z^n, \quad (z \in \mathbb{C}, z \neq 0).
\end{align}
The left-hand side can be expanded as
\begin{align}
  e^{xz/2} e^{-x/2z} 
  = \sum_{n = -\infty}^{\infty} \qty[ \sum_{l = \text{max}\qty(0, -n)}^{\infty} \frac{(-1)^l}{l! \Gamma(l + n + 1)} \qty(\frac{x}{2})^{2l+n} ] z^n, 
\end{align}
where we used $ k = n + l $ and restricted the $l$-summation to satisfy $ k = n+ l \geq 0 $.
For an integer $n \geq 0$, this relation straightforwardly gives the Bessel function definition in Eq.~\eqref{eq:Bessel_function}:
\begin{align}
    e^{xz/2} e^{-x/2z} 
  &= \sum_{n = -\infty}^{\infty} \qty[ \sum_{l = 0}^{\infty} \frac{(-1)^l}{l! \Gamma(l + n + 1)} \qty(\frac{x}{2})^{2l+n} ] z^n \notag \\
  &= \sum_{n = -\infty}^\infty J_n(x) z^n.
\end{align}
For an integer $ n \leq 0 $, we can rewrite this relation as
\begin{align}
    e^{xz/2} e^{-x/2z} 
  &= \sum_{n = -\infty}^{\infty} \qty[ \sum_{l = -n}^{\infty} \frac{(-1)^l}{l! \Gamma(l + n + 1)} \qty(\frac{x}{2})^{2l+n} ] z^n \notag \\
  &= \sum_{n = -\infty}^{\infty} \qty[ \sum_{r = 0}^{\infty} \frac{(-1)^{r-n}}{(r-n)! \Gamma(r + 1)} \qty(\frac{x}{2})^{2r-n} ] z^n \notag \\
  &= \sum_{n = -\infty}^{\infty} J_{n}(x)\, z^n,
\end{align}
where we used $ r = l + n $ and $ J_n (x) = (-1)^n J_{-n}(x) $.
Inserting $ z = e^{i\phi} $, we have Eq.~\eqref{eq:jacobi_anger}. In the modified Bessel function version, using the definition shown in Eq.~\eqref{eq:modified_bessel_function} and setting $ \phi \to \phi + \pi $, we have
\begin{align}
  e^{i(iz)\sin(\phi + \pi)} = e^{z\sin\phi}
  &= \sum_{n = -\infty}^\infty J_n(iz) e^{in(\phi + \pi)} \notag \\
  &= \sum_{n = -\infty}^\infty (-i)^n I_n(z) e^{in\phi}.
\end{align}
Figure~\hyperref[fig:Bessel_functions]{\ref*{fig:Bessel_functions}} shows the plots of the Bessel function $ J_n(x) $ and the modified Bessel function $ I_n(x) $ for several $ n $ values.
Since the Bessel function is related to $ e^{i\theta} $ and the modified Bessel function is related to $ e^{\theta} $, the Bessel function oscillates while the modified Bessel function exponentially increases.

\section{Exact Fourier Coefficients \label{app:Exact_Fourier_Coefficients}}

When the SAW wavelength is not much longer than the lattice constant, the approximation in Eq.~\eqref{eq:Delta_approx} is no longer valid, and the coefficients $ g_{a, n} $ in Eq.~\eqref{eq:Kitaev_honeycomb_majorana_saw_fourier} must be replaced by the exact coefficients $ g^{\text{exact}}_{a, n} $.
These exact coefficients are defined through the Fourier series
\begin{align}
  J_a e^{-\beta \qty(\Delta_{ij}(a, t)-1)}
   = \sum_{n \in \mathbb{Z}} g^{\text{exact}}_{a, n} e^{in\eta},
   \label{eq:exact_Fourier_series}
\end{align}
where $ \eta = \bm{Q}\cdot\frac{\bm{R}_i + \bm{R}_j}{2} - \Omega t $.
Without any approximation, $ \Delta_{ij}(a, t) $ can be written as
\begin{align}
  &\Delta_{ij}(a, t) = \frac{1}{\abs{\bm{\delta}_a}} \abs{-\bm{\delta}_a + \bm{w}_a(\eta)}, \notag \\
  &\bm{w}_a(\eta) = 2s_a
  \begin{pmatrix}
    u_{0x} \sin\qty(\eta + \phi_x) \\
    u_{0y} \sin\qty(\eta + \phi_y)
  \end{pmatrix},
\end{align}
with $ s_a = \sin\qty(\frac{\bm{Q} \cdot \bm{\delta}_a}{2}) $.
Inverting the Fourier series in Eq.~\eqref{eq:exact_Fourier_series}, we obtain the exact coefficients as
\begin{align}
  g^{\text{exact}}_{a,n}
  = \frac{J_a}{2\pi} \int_0^{2\pi} d\eta\,
  \exp\qty[
    -\beta\qty(
      \frac{\abs{-\bm{\delta}_a + \bm{w}_a(\eta)}}{\abs{\bm{\delta}_a}} - 1
    )
  ]
  e^{-in\eta}.
  \label{eq:exact_Fourier_coefficients}
\end{align}

\section{Majorana Gap in Kitaev Quantum Spin Liquids \label{app:Majorana_gap_Kitaev_QSL}}

The Hamiltonian for the Kitaev quantum spin liquid is given by~\cite{Kitaev-2006}
\begin{align}
    \hat{H}_{\text{Kitaev}} = -\sum_{a} \sum_{\ev{i,j}\in a} K_a \hat{S}^a_i \hat{S}^a_j, \label{eq:Kitaev_Hamiltonian}
\end{align}
where $ \ev{i, j} \in a \ (a = x,y,z) $ denotes the nearest-neighbor sites connected by the $ a $-bond,
$ \hat{S}^a_i $ is the $ a $-component of the spin-1/2 operator at site $ i $, and $ K_a $ is the Kitaev exchange coupling on the $ a $-bond.
To solve the Kitaev quantum spin liquid, we introduce four Majorana fermions $ \hat{c}_i $ and $ \hat{b}^a_i $ with $ \hat{S}^a_i = (i/2) \hat{b}^a_i \hat{c}_i $, and the Hamiltonian in Eq.~\eqref{eq:Kitaev_Hamiltonian} takes the form
\begin{align}
    \hat{H}_{\text{Kitaev}} = \frac{i}{4}\sum_{a} \sum_{\ev{i, j} \in a} K_a \hat{u}_{ij}(a) \hat{c}_i \hat{c}_j,
\end{align}
where $ \hat{u}_{ij}(a) = i \hat{b}^a_i \hat{b}^a_j $ is the $ \mathbb{Z}_2 $ gauge field defined on the $ a $-bond.
Since $ \hat{u}_{ij}(a) $ commutes with the Hamiltonian, the $ \mathbb{Z}_2 $ gauge field is a conserved quantity, taking the values $ \pm 1 $.
Thus, the Kitaev quantum spin liquid reduces to itinerant Majorana fermions coupled to a static $ \mathbb{Z}_2 $ gauge field.
In this study we consider the ground state of the isotropic Kitaev quantum spin liquid where $ K_x = K_y = K_z = K $ and $ \hat{u}_{ij}(a) = +1 $ for all bonds.

Applying the van Vleck expansion in Eq.~\eqref{eq:van_Vleck_expansion} to the SAW-driven Kitaev quantum spin liquid, we obtain the effective Hamiltonian up to first order in $ \Omega^{-1} $ as
\begin{widetext}
\begin{align}
  \hat{{H}}^{(\text{vV})}_{\text{Kitaev, eff}}
  & = \frac{iK}{4} \sum_{a = x, y, z} \sum_{\ev{i,j}\in a} I_0(A_a) \hat{c}_i \hat{c}_j \notag \\
  & \quad - \frac{iK^2}{4\Omega} \sum_{\ev{\ev{i, j}}}
    \sum_{n = 1}^{\infty} \frac{1}{n} I_n(A_a) I_n(A_b)
    \sin\qty[n\bm{Q}\cdot\frac{\bm{R}_i-\bm{R}_j}{2} + n(\beta_a-\beta_b)]
    \hat{c}_i \hat{c}_j
  + \mathcal{O}(\Omega^{-2}) \label{eq:Kitaev_honeycomb_majorana_saw_effective_full},
\end{align}
\end{widetext}
with $ A_a = A_a(\bm{Q}) $.
The Hamiltonian in Eq.~\eqref{eq:Kitaev_honeycomb_majorana_saw_effective_full} has spatial translation symmetry and can be diagonalized by crystal momenta.
The Majorana energy spectrum around the Dirac points can be written as $ E(\bm{k}) = \sqrt{v^2_{\text{Kitaev}}\bm{k}^2 + \Delta_{\text{SAW}}^2} $, where $ \Delta_{\text{SAW}} $ denotes the SAW-induced Majorana gap.

\bibliography{reference.bib}

\end{document}